\documentclass[%
superscriptaddress,
 amsmath,amssymb,
 aps, physrev,
]{revtex4-2}
\usepackage[utf8]{inputenc}
\DeclareUnicodeCharacter{2080}{$_0$}
\DeclareUnicodeCharacter{2212}{-}

\usepackage{graphicx}
\usepackage{dcolumn}
\usepackage{bm}

\usepackage{xcolor}

\begin{document}

\preprint{APS/123-QED}

\title{\textbf{Point Defects in L1$_0$ FePt: Impact on Structure, Magnetic Moment and Magnetic Anisotropy} 
}%

\author{Olle Heinonen}
\email{Contact author: olle.heinonen@seagate.com}
\affiliation{Recording Head Operations, Seagate Technology, 7801 Computer Ave., Bloomington, MN 55435}
\author{Intuon Chatratin}
\affiliation{Seagate Research Group, Seagate Technology, 7801 Computer Ave., Bloomington, MN 55435}
\author{Sabrine Hachmioune}
\affiliation{Seagate Research Group, Seagate Technology,
 26 Ayer Rajah Crescent,
 Singapore 139944}
\author{Timothy J. Klemmer}
\affiliation{Recording Media Operations, Seagate Technology, Fremont, CA 94538, USA}
\author{Aneesh Venugopal}
\affiliation{Seagate Research Group, Seagate Technology, 7801 Computer Ave., Bloomington, MN 55435}
\author{Volker Blum}
\affiliation{Thomas Lord Department of Mechanical Engineering and Materials Sciences, Duke University, Duke University, Durham, North Carolina 27708, USA}
\author{Xingtao He}
\affiliation{Thomas Lord Department of Mechanical Engineering and Materials Sciences, Duke University, Duke University, Durham, North Carolina 27708, USA}

\date{\today}

\begin{abstract}
We use first-principles density functional theory calculations to study the effect of defects on structure and magnetic moments and magnetic anisotropy energy (MAE) in L1$_0$ FePt in the dilute limit. We find that interstitial B, C, N, and O defects have large effects on the MAE that stem from rather long-range spin density perturbations about the defect. Spin-orbit coupling also introduces a slight canting in Fe moments in the second shell about the interstitial defect. Our results affirm that small densities of interstitial defects in technological applications of L1$_0$ FePt, such as granular recording medium in magnetic recording, can have large effects on the magnetocrystalline anisotropy energy that is crucial to thermal stability of the recorded information.
\end{abstract}

\maketitle

\section{\label{sec:level1}Introduction}

Increasing demand for data storage, accelerated recently by data-intensive artificial intelligence development and deployment, drives research and development for increasing data storage capacity. The work-horse in data centers is still magnetic hard disk drives (HDDs), because they are cost-effective and provide high areal densities (data per unit area on the magnetic storage disks). In HDDs, data are written on magnetic granular media. In order to increase storage density, the size of written bits is reduced, which in turn leads to a reduction in the grain size of the magnetic recording medium. As the grains get smaller, the thermal stability, quantified by $K_uV/(k_BT)$, where $K_u$ is the (uniaxial) magnetic anisotropy energy density of the magnetic material, $V$ is the grain volume, $k_B$ is Boltzmann's constant, and $T$ is temperature, suffers unless $K_u$ can be increased. But increases in $K_u$ increases the anisotropy field that has to be overcome during recording with the consequence that the magnetic induction field during writing has to increase. However, the available induction field strength from FeCo alloys permanent magnets used in magnetic recording is less than 2.45~T, the Slater-Pauling limit\cite{Slater1936,Pauling1938}. Recent developments have brought HDDs that utilize heat-assisted magnetic recording (HAMR) to commercial markets\cite{Weller1999,Rottmayer2006,Kryder2008,Kautzky2018}. The basic principle in HAMR is to use near-field laser irradiation to raise the temperature of the recording medium grains to their Curie temperature $T_C$\cite{Weller2014}. The anisotropy energy density vanishes at $T_C$ and increases rapidly as the grains cool down. A relatively small magnetic field, about one Tesla, can then write by setting the magnetization direction of the grains as they cool down. With a sufficiently high $K_u$, the recorded information is then thermally stable when the grains are cooled to ambient temperatures. More generally, the requirements on the material in the recording medium grains are that $K_uV/(k_BT)\agt 50$ for thermal stability, that $T_C$ is well above room temperature, and that the magnetization density $M_S$ of the grains is large enough that the stray field from the grains yield a signal large enough that read-back yields reliable results, typically $M_S\sim 10^5$~A/m. HAMR HDDs use recording media based on L1$_0$ FePt\cite{Weller2016}. This is in some ways a magical material: its saturation magnetization density is about $1\times10^5$ A/m; its Curie temperature is very high, about 705~K, necessary as the ambient temperature in HDDs can reach 350~K; its magnetic anisotropy energy density is very high, reaching about 7~MJ/m$^3$ or a magnetic anisotropy energy (MAE) of about 3.3~meV per FePt formula unit (f.u.)\cite{Staunton2004,Burkert2005} from ab-initio density functional theory (DFT) calculations; it can - after tremendous efforts in materials sciences - be sputtered with high throughput, with controlled grain size distributions and almost perfect L$1_0$ order with the (100) axis along the growth direction\cite{Hono2018}. 
The very high MAE results in an anisotropy induction field $B_K=2K_u/M_S$ near 5~T even at room temperature. 
The large MAE in L1$_0$ FePt stems from the spin-orbit coupling (SOC) that arises because of the heavy Pt atoms\cite{shick2003coulomb,Burkert2005,maclaren2005first}. The Fe 3d orbitals hybridize with the Pt 5d orbitals. The hybridization and size of Pt leads to a tetragonal distortion along the $c$-axis, which we take to be parallel to the coordinate system's $z$-axis. This breaks the cubic symmetry of the Fe 3d orbitals and leads to large differences between matrix elements of the $L_x$ and $L_z$ angular momentum operators, which are central to the SOC within second-order perturbation theory, leading to a large SOC.

The sputtering process that yields magnetic recording media in commercial HDDs is quite complicated - nucleation seeds with a particular density have to be generated, and subsequent grain growth has to be segregated in order to thermally and magnetically isolate grains from each other, while at the same time the grains attain an L1$_0$ structure with as close to ideal magnetic properties as possible\cite{Lyubina2006}. However, in practice, these grains are not perfect. Defects can arise because of introductions of elements other than Fe and Pt during the deposition and growth processes, for example from seed layers, added segregants\cite{granz2013granular}, such as boron, carbides, nitrides or oxides; elements such as Ag or Au that may enhance the FePt L1$_0$ kinetic ordering \cite{granz2013granular,hono2019l10}, elements such as Co or Cu that may be added to tune the intrinsic magnetic properties, such as Curie temperature (Co) or moment and anisotropy (Cu), of the grains, or unintended contaminants from the deposition tools. 
Further possible defects may include, for example, stacking faults, anti-site defects, and off-stoichiometry that may arise from incomplete L1$_0$ formation. In order to maximize the functional properties of the material, it is important to understand how such defects affect the magnetic properties of the FePt grains\cite{Barmak2005,Aas2011,Aas2013,Shen2011,Wolloch2017}.  There have been a number of earlier experimental studies and theoretical studies using electronic structure theory examining properties of isolated defects such as Cu\cite{Berry2007}, Ag\cite{jia2014physical,pramchu2016suppressing}, B, N\cite{Obeidat2023,streubel2021effect}, O, and C\cite{Obeidat2023,choi2021upper,gilbert2013}. However, the computational studies do not use the same computational approaches, which makes it difficult to directly compare results from different studies. Some of them also used computational supercells that were rather small, casting in doubt that properties for the dilute limit were obtained. The purpose of our work is to present calculated results using density functional theory, with calculations all done on an equal footing, and with carefully monitored convergence properties. In particular, we examine Co, Cu, Ag, and Au substitutional defects, and B, C, N, and O interstitial defects, and present results for their effect on structural and magnetic properties. We also relate these to the change in electronic structure that arises from the point defects.

\section{Methods}\label{sec:methods}
In our calculations, we use the all-electron DFT\cite{hohenberg1964inhomogeneous,kohn1965self} code FHI-aims\cite{Blum2009FHIaims,abbott2026roadmap} with exchange-correlation treated within the Perdew-Burke-Ernzerhof (PBE) generalized gradient approximation (GGA)\cite{perdew1996generalized}. FHI-aims has recently added a capability\cite{He2026} to calculate the MAE using the force theorem\cite{Weinert1985ForceTheorem,Daalderop1990ForceTheoremMAE,Wang1993StateTracking,Wang1996ValidityForceTheorem}. In practice, this is done by converging the scalar-relativistic electronic structure and calculating its total energy including spin-orbit coupling (SOC) within second-order perturbation theory\cite{Huhn2017} with the spin quantization axis set along the crystallographic $c$ axis, which is the easy axis in FePt. We then rotate the spin quantization axes in the matrices that encode the SOC to a hard axis direction, in our case the $a$ or $b$ axis in FePt, and re-calculate the SOC energy. The MAE is obtained as the difference between the SOC energy for the two spin orientations. The implementation and benchmarking of this method are detailed in a separate publication. 

As a structural base unit we use a four-atom pseudo-fcc unit cell of FePt. Convergence studies showed that the ``tight'' default\_2020 basis set in FHI-aims together with a $12\times12\times12$ k-point mesh give adequate convergence of structural and electronic/magnetic properties. 
See Appendix~\ref{appendixA} for details about convergence testing.
The converged structure for our 4-atom unit cell has lattice constants $a=b=3.857$~{\AA} (with an in-plane nearest-neighbor distance of 2.727~{\AA}), and $c=3.763$~{\AA}, using a force convergence criterion of 0.01~eV/{\AA}, both for the 4-atom cell as well as for all subsequent calculations. The spin magnetic moment is 3.300~$\mu_B$/f.u.\footnote{We use the base chemical composition of one Fe and one Pt per primitive unit cell as reference formula unit (f.u.)}, and the MAE is 3.038~meV/f.u. These results are in good agreement with results obtained using the local density approximation in Wien2k and also well in line with other published results\cite{Burkert2005,Khan2016,marciniak2022dft,Lethole2022}. We will use Hirshfeld moments to quantify the local spin moments on different atoms, as Hirshfeld moments tend to be more basis-independent than Mulliken moments\cite{marenich2012}. For L1$_0$ FePt in our calculations, the Hirshfeld charges (spin moments) are -0.110~$e$ and +0.110~$e$ (2.909~$\mu_B$ and 0.392~$\mu_B$) on the Fe and Pt, respectively.

For Cu, Co, Ag, and Au substitutional defects we used a 108-atom supercell as base with a single defect, obtained by a $3\times3\times3$ replication of the 4-atom base cell, and we used a $4\times4\times4$ k-point mesh, with the same reciprocal-space k-point density as the $12\times12\times12$ k-point mesh for the 4-atom cell. For B, C, N, and O interstitial defects, we used both the 108-atom base cell and also a 256-atom base cell with a $3\times3\times3$ k-point mesh, each with a single defect, to verify that strains caused by the point defects were well converged already in the 108-atom base cell. First, we inspected the displacements of the 2nd-shell neighbors about the interstitial defect. These displacements were less than 0.002~{\AA} relative to the pristine bulk FePt, suggesting the atomic structure and therefore also strain were well converged already for the 108-atom cells. We then compared the total non-SOC energy of 108-atom (256-atom) L1$_0$ FePt with the total non-SOC energy of the defective 108-atom (256-atom) supercells. This energy difference $\Delta E_{\rm tot}(108)$ for the 108-atom cell, and $\Delta E_{\rm tot}(256)$ for the 256-atom cell, encodes the strain energy, including exchange-correlation contributions, as well as the defect energy. The normalized difference $\Delta E_{\rm tot}(256)/128-\Delta E_{\rm tot}(108)/54$ should approach zero for the same basis set and k-point density if the strain energy is fully relaxed in the 108-atom cell.  We found this difference to be between 0.01~eV and 0.03~eV for all for interstitial defects, indicating that even though the structures have relaxed in the 108-atom cells, there may be contributions to the total energy that have not. In Sec.~\ref{subsec:substitutional} we typically use the 108-atom base cells for the substitutional defects as the lattice distortions are considerably smaller than for the interstitial defects.

We complemented some of the FHI-aims calculations with the 256-atom base cell with self-consistent SOC calculations using the OpenMX code\cite{Ozaki2003_PAO,Ozaki2004_Basis,Ozaki2005_Projector}. We used the relaxed geometries obtained from FHI-aims, and Fe6.0H-s2p2d2f1, Pt7.0-s2p2d2f1, and B7.0-s2p2d1 (O6.0-s2p2d1) relativistic pseudopotentials for Fe, Pt, and B(O) with the PBE-GGA exchange-correlation potential, electronic energy cutoff of 300~eV, an electronic temperature of 300~K, the default self-consistent convergence criterion of dUele=$1\times10^{-7}$,  
and a $3\times3\times3$ k-point grid.

\section{Results}\label{sec:results}
We first recap the properties of pristine FePt. The  lattice constants are $a=b=3.857$~{\AA} with an in-plane nearest-neighbor distance of 2.727~{\AA}, and $c=3.763$~{\AA}. The spin magnetic moment is 3.300~$\mu_B$/f.u., and the Hirshfeld spin moments are 2.909~$\mu_B$ and 0.392~$\mu_B$ on the Fe and Pt, respectively, with Hirshfeld charges of -0.110~$e$ and +0.110~$e$ on Fe and Pt, respectively; the MAE is 3.038~meV/f.u.
\subsection{Substitutional defects}\label{subsec:substitutional}
The Cu, Co, Ag, and Au all enter as substitutional defects. Copper (3d$^{10}$4s$^1$) and Co (3d$^7$4s$^2$) both have 3d states that bond with the Fe (3d$^6$4s$^2$) 3d states at the Fermi surface, and hybridize with the Pt (5d$^9$6s$^1$) 5d states. Cobalt preferably substitutes on Fe sites (Co and Fe form very similar L1$_0$ structures with Pt\cite{newkirk1950ordering}); Cu also forms a stable L1$_0$ structure FeCuPt$_2$ with Fe and Pt\cite{gilbert2014probing}, indicating that Cu preferentially goes on Pt sites. Silver\cite{jia2014physical}, Au, and Cu\cite{streubel2021effect} preferably substitute on Pt sites. Streubel {\em et al.}\cite{streubel2021effect} suggested Cu preferentially substitutes on Pt sites,  so we examined Cu both on Fe and Pt sites. In Table I\ref{table:1} we summarize the structural and magnetic properties based on the 108-atom cell. Our results discussed below all refer to values for the 108-atom cell.
\begin{table}
\caption{\label{table:1} Spin magnetic moment, MAE, and in-plane bond distance in {\AA} for the substitutional defects Co, Cu Ag, and Au}
\begin{ruledtabular}
    \begin{tabular}{lccc}
    {\bf System} & {\bf $M$} ($\mu_B$/f.u.) & {\bf MAE} (meV/f.u.) & {\bf In-plane bond distance} ({\AA}) \\
    FePt                 & 3.300 & 3.038 & 2.727 \\
    Fe$_{53}$Pt$_{54}$Co & 3.292 & 2.985 & 2.689 \\
    Fe$_{53}$Pt$_{54}$Cu & 3.256 & 3.005 & 2.743 \\
    Fe$_{54}$Pt$_{53}$Cu & 3.294 & 2.992 & 2.668 \\
    Fe$_{54}$Pt$_{53}$Au & 3.300 & 2.948 & 2.732 \\
    Fe$_{54}$Pt$_{53}$Ag & 3.294 & 2.949 & 2.782 \\
\end{tabular}
\end{ruledtabular}
\end{table}
The spin magnetic moment $M$ and the MAE listed in Table~\ref{table:1} are those obtained for the full 108-atom supercell and divided by 54.

Cobalt forms high-moment alloys with Fe\cite{Ellis1941,burkert2004giant}, and CoPt also forms an L1$_0$ structure\cite{newkirk1950ordering} with almost the same MAE as L1$_0$ FePt but with a slightly lower moment, about 2.38~$\mu_B$/f.u., than L1$_0$ FePt. The Fe-Co bond distance in the body-centered cubic (A2 disordered) phase of CoFe is about 2.47~{\AA}, shorter than the in-plane Fe-Fe bond distance in L1$_0$ FePt. Indeed, the Co substitution leads to a reduction in the in-plane Fe-Co distance, to 2.689~{\AA}, compared to the 2.727~{\AA} bond distance in L1$_0$ FePt. The Fe-Co hybridization leads to smaller spin moment on Co than on Fe, about 1.89~$\mu_B$, which is offset to some extent by an increase in the spin moment of the neighboring Fe to 2.953~$\mu_B$. The net result is a slight reduction of the total spin moment from 3.300~$\mu_B$/f.u. to 3.292~$\mu_B$/f.u., that is, a reduction of about 0.3\% for a 1\% defect density. The MAE suffers a small reduction of about 1.7\%, which we attribute to a slight disruption of the hybridization with the Pt 5d orbitals. 

Copper binds more weakly to Fe than Co with in-plane Cu-Fe bond lengths 2.743~{\AA}, a slight elongation of about 0.01~{\AA}, for Cu substitutional on Fe sites. The Hirshfeld spin moment on Cu is only about 0.1$\mu_B$. This, coupled with a slight loss of moment on nearby Fe and Pt, leads to a reduction of the total spin moment to 3.256~$\mu_B$/f.u., a reduction of about ~1.3\%. That is, the loss of total moment corresponds approximately to the reduction of moment on the defect site. The loss of MAE is very similar to that of a Co substitutional defect, which we again attribute to a reduction in hybridization with Pt 5d orbitals. This is supported by a loss of net Hirshfeld charge, about 0.02~$e$, on Pt near the Cu. Copper on a Pt site (Cu$_Pt$) instead of on an Fe site (Cu$_Fe$) leads to very small differences: a total spin moment for the 108-atom cell of 177.89~$\mu_B$ with Cu on Pt site vs. 175.80~$\mu_B$ on an Fe site; replacing the Pt leads naturally to a smaller loss of moment. The total MAE is 161.54~meV vs. 162.28~meV, the latter value for the pristine 108-atom cells, a slightly larger loss of MAE by replacing the heavy Pt with Cu. We also calculated the spin moment per f.u. for increasing Cu concentration on Fe sites in a simple study that did not take into account different defect realizations per concentration. Converting the spin moment per f.u. ($\mu_B$) to magnetization density (spin magnetic moment per unit volume in units of A/m), we found that the spin magnetization density decreases very linearly from $1.094\times10^5$~A/m for pure FePt to $9.4\times10^4$~A/m for a Cu concentration of 16.7\%, results very similar to those by Gilbert {\em et al.}\cite{gilbert2013}. 

Gold and Ag\cite{jia2014physical} both substitute on a Pt site. As Pt contributes only slightly to the total spin moment, with 0.396~$\mu_B$ per Pt atom, we would not expect much change in the total moment with these substitutions. Indeed, Au substitution leads to no discernible loss in moment, while Ag substitution leads only to a 0.3\% loss in moment. Jia {\em et al.}\cite{jia2014physical} noted a $\sim1$\% reduction in moment for a higher Ag concentrations, about 3\%. The MAE is very similar for the Au and Ag substitutions, with a loss of about 3\% of MAE for a 1\% defect concentration. Because the defects substitute on a Pt site, this will necessarily locally change the hybridization with Fe 3d orbitals, which would be expected to lead to a reduction in the MAE.

\subsection{\label{subsec:initerstitials}Interstitial defects: B, C, N, and O}

\begin{figure}
\caption{Bond distortions of Fe and Pt near the defect relative to L1$_0$ FePt for interstitial B, C, N, and O.}
\includegraphics[width=\textwidth]{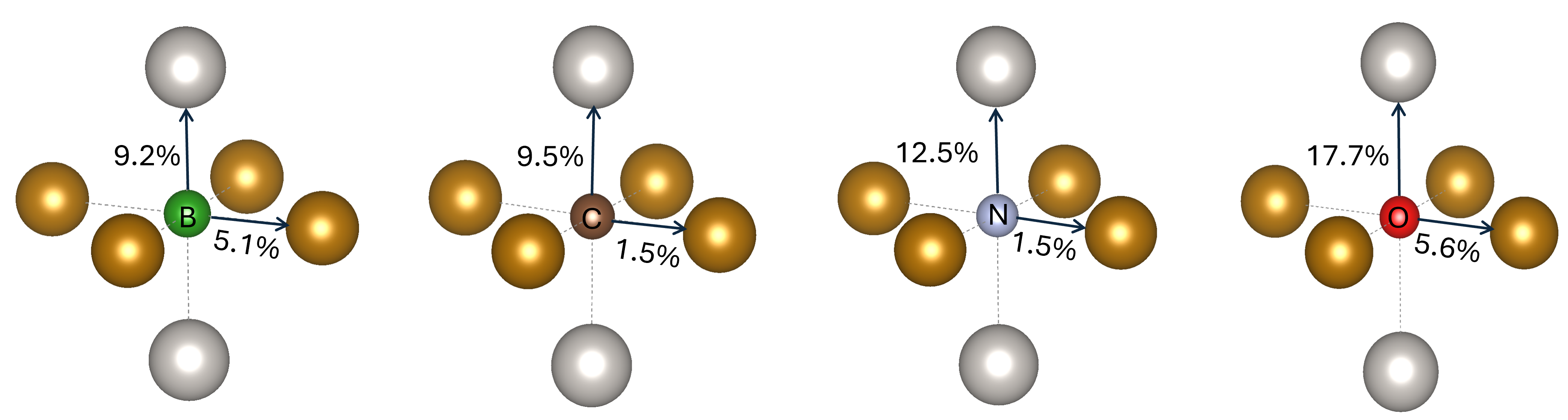}
\label{fig:bond_distortions}
\end{figure}

The elements B, C, N, and O are all very small with 2p valence electrons. One would therefore expect these defects to be interstitial in either Fe or Pt planes. Indeed, earlier work by Streubel {\em et al.}\cite{streubel2021effect} examined single B and two defects (B and Cu) in FePt, and found the lowest-energy site for B to be interstitial in the Fe plane, lower by about 0.1~eV than in the Pt plane for a 32-atom base cell. We examined interstitial positions for these elements in both Fe and Pt planes and found a very slight energetic preference for octahedral sites in the Fe plane, with the energy for the interstitial in the Fe plane lower than for in the Pt plane by 3.5~meV, 12.5~meV, 26.8~meV, and 47.0~meV for B, C, N, and O, respectively, for 108-atom base cells. The defect sites preserve the octahedral symmetry with the defect and Pt above and below aligned, and the Fe atoms equidistant from the defect. The Pt-Pt distance between Pt at adjacent Pt planes with the defect in the middle between the two Pt is elongated, and the near neighbor Fe positions in the plane of the defect somewhat distorted from the defect but still in the same plane. We also checked by distorting the defect from its symmetric octahedral site but found that subsequent relaxation restored the octahedral symmetry. Figure~\ref{fig:bond_distortions} illustrates the distortions of the Pt and Fe about the interstitial defect.

In general, one would expect the interstitial defects not to cause large changes to the total spin moment, while the structural distortions may lead to significant changes in the MAE. Table~\ref{table:2} summarizes the magnetic and structural properties of 108+1 atom cells and 256+1 atom cells. We note that the inter-planar Pt-Pt and Fe-Fe separations are very close to those for the 108+1-atom and 256+1-atom cells, with the largest difference for the O$_i$ defect, for which the Pt-Pt and Fe-Fe inter-planar separations differ by 0.01~{\AA} between the two cell sizes. This is consistent with the strain energy being relaxed in the 108+1-atom cells, as described in Sec.~\ref{sec:methods}. Nevertheless, the magnetic properties are not fully converged in the 108+1-atom cells, even though the structural properties seem well converged. In Table~\ref{table:2}, $\Delta M$ is the difference between the total spin magnetic moment in the defect structure and that of the corresponding pristine FePt system, and $\Delta_{\rm MAE}$ correspondingly shows the difference of the total MAE.    

\begin{table}
\caption{\label{table:2}Total spin magnetic moment $M_{\rm tot}$, spin moment $M$ per f.u.; $\Delta M$ is the change in total moment relative to pristine FePt, total MAE, MAE/f.u., and $\Delta_{\rm MAE}$ is the change in total MAE relative to pristine FePt 
for the interstitial defects B, C, N, and O}
\begin{ruledtabular}
    \begin{tabular}{lcccccc}
    {\bf System} & {\bf $M_{\rm tot}$} ($\mu_B$) & $M$/f.u. & ${\bf \Delta M}$ ($\mu_B$) & {\bf MAE} (meV) & MAE/f.u. (meV) &$\Delta_{\rm MAE}$ (meV)\\
    Fe$_{54}$Pt$_{54}$  & 178.201 & 3.300 & 0     & 164.029& 3.038 & 0 \\
    Fe$_{54}$Pt$_{54}$B & 176.957 & 3.277 & -1.244 & 153.196 &2.837& -10.833 \\
    Fe$_{54}$Pt$_{54}$C & 177.113 & 3.280 & -1.088 & 141.391 &2.618& -22.638 \\
    Fe$_{54}$Pt$_{54}$N & 177.961 & 3.296 & -0.240 & 138.910 &2.572& -25.118  \\
    Fe$_{54}$Pt$_{54}$O & 179.513 & 3.324 & 1.311 & 150.589 &2.789& -13.440 \\
    Fe$_{128}$Pt$_{128}$  & 422.403 & 3.300 & 0     & 388.809 & 3.038& 0  \\
    Fe$_{128}$Pt$_{128}$B & 421.549 & 3.293 & -0.854 & 382.326&2.987 & -6.423 \\
    Fe$_{128}$Pt$_{128}$C & 421.601 & 3.294 & -0.801 & 375.641&2.935 & -13.168 \\
    Fe$_{128}$Pt$_{128}$N & 422.298 & 3.299 & -0.105 & 371.891&2.905 & -16.918 \\
    Fe$_{128}$Pt$_{128}$O & 423.691 & 3.310 & 1.288 & 379.860&2.968 & -8.949 \\
    \end{tabular}
    \end{ruledtabular}
\end{table}
We note that a small defect concentration, about 1\% for the 108-atom cell, and about 0.4~\% for the 256-atom cell, leads to surprisingly large reduction the MAE, between 10~meV and 25~meV for the 108-atom cell, and between 6~meV and 17~meV for the 256-atom cell. This corresponds to reduction of the MAE of up to 15\% and 4\%, respectively, for N interstitial defects. To put it differently: a 1\% defect concentration of N$_i$ can cause a 15\% reduction in the MAE. For comparison, Streubel {\em et al.}\cite{streubel2021effect} found a reduction of the magnetic anisotropy energy density $K_u$ of about 11\% for a B concentration of about 3\%, not inconsistent with our results. Obeidat {\em at al.}\cite{Obeidat2023} calculated the magnetic properties of O and N interstitials in supercells with defect concentrations ranging from 6.25\% to 25\%, and found a reduction of the MAE and total magnetic moments of 43\% (9\%) and 2.2\% (2\%), respectively for N (O) interstitial defects. We note that their results are consistent with ours. Choi {\em et al.}\cite{choi2021upper} calculated the magnetic moment and MAE of C-doped FePt with a C concentration of 20\%. They found a reduction of the magnetic moment of about 15\%, and a massive reduction of about 85\% of the MAE for 20\% C$_i$ concentration (very much higher than in our study).

\begin{figure}
\caption{Hirshfeld charges on Fe (left axes) and Pt (right axes) as a function of distance $r$ from the defect for B$_i$ (top left), C$_i$ (top right), N$_i$ (bottom left) and O$_i$ (bottom right) in 256-atom systems with a single defect. For $r>6$~{\AA}, the charges have attained their pristine FePt values of -0.110~$e$ and +0.110~$e$, respectively.  This figure was produced by Microsoft Copilot GPT-5.6 using a python script that assembled the figure from the FHI-aims Hirshfeld charges in the output files.}
\includegraphics[width=\textwidth]{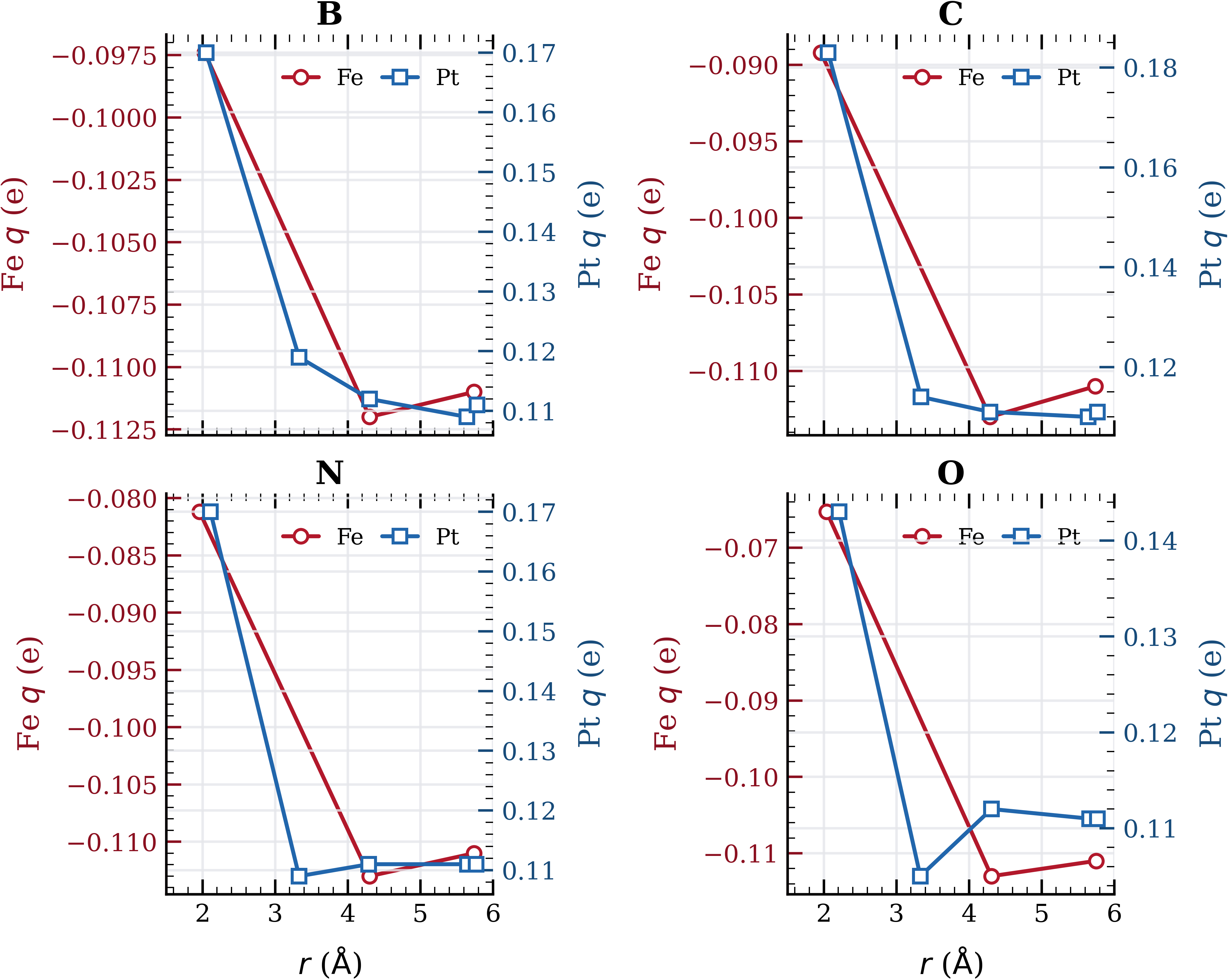}
\label{fig:TableIII_figure_q}
\end{figure}

\begin{figure}
\caption{Hirshfeld spin moments on Fe (left axes) and Pt (right axes) as a function of distance $r$ from the defect for B$_i$ (top left), C$_i$ (top right), N$_i$ (bottom left) and O$_i$ (bottom right) in 256-atom systems with a single defect. For $r>6$~{\AA}, the spin moments have attained their pristine FePt value of 2.909~$\mu_B$ and 0.392~$\mu_B$, respectively. This figure was produced by Microsoft Copilot GPT-5.6 using a python script that assembled the figure from the FHI-aims Hirshfeld charges in the output files.}
\includegraphics[width=\textwidth]{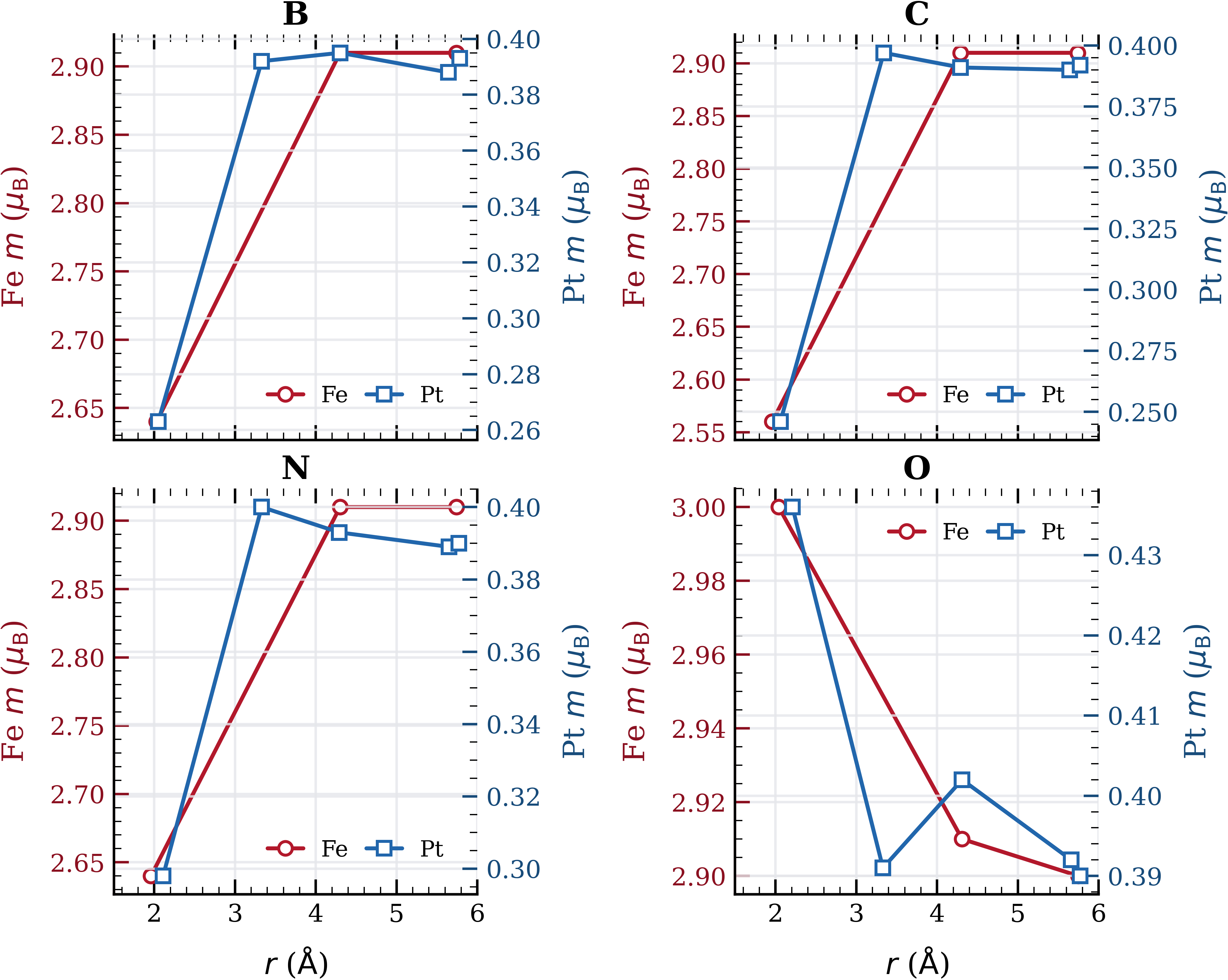}
\label{fig:TableIII_figure_m}
\end{figure}

In order to better understand the relation between structural distortion, spin density, and MAE, we will now analyze charge and spin density distributions in the defective systems. This will also shed some light on why the MAE change induced by a defect differs between the 108-atom cell and the 256-atom cell even though strain energy and structural properties appear converged in the 108-atom cell. 
Figures~\ref{fig:TableIII_figure_q} and~\ref{fig:TableIII_figure_m} depict the Hirshfeld charges and spin magnetic moments, respectively, on the Fe and Pt atoms as functions of the distance $r$ from the defect. The values are calculated from converged charge and spin densities {\em without} SOC\footnote{We note that spin is a good quantum number without SOC while it is not with SOC included. This makes the analysis with SOC more complicated (see Table\ref{table:openmx_BO_spin_orbital}). The overall spin moments are not much affected by SOC and are originate primarily from Fe moments with a smaller contribution from exchange-induced Pt moments -- this is of course different from MAE, which arises entirely because of SOC.}. The detailed values are reported in Table~\ref{table:3} in Appendix~\ref{appendixB}. 
All defects acquire a Hirshfeld charge that is negative and of about the same magnitude, $~-0.2$~$e$. The nearest-shell Fe all lose some fraction of an electron, with the net charge magnitude on the nearest-shell Fe becoming progressively smaller going from B to C to N to O, while the nearest-shell Pt all lose some fraction of an electron. The Hirshfeld spin moments, however, behave quite differently. The spin moments of B, N, and C are all negative, anti-parallel to the Fe and Pt moments, with the C spin moment largest in magnitude ($-0.140$~$\mu_B$), followed by B ($-0.103$~$\mu_B$), and N ($-0.053$~$\mu_B$). In contrast, the O moment is parallel to those of Fe and Pt, with an appreciable magnitude, about $0.234$~$\mu_B$, with the nearest-shell Fe and Pt also gaining some moment ($0.089$~$\mu_B$ and $0.041$~$\mu_B$, respectively). This accounts for the net increase in moment in the FePtO$_i$ system. All charges and spin moments converge rapidly to their bulk-like values -- the perturbations are basically confined to the nearest-shells Fe, while the perturbations on the Pt sites are smaller but extend farther, to the fourth or fifth Pt shell about the defect site. 


\begin{figure}[h]\caption{Spin densities for interstitial B, C, N, and O in a (100) plane through the defect. The net Hirshfeld moments on the atoms are indicated with Pt above the defect and Fe on each side. The spin densities for B, C, and N form a doughnut-like structure between the defect and the neighboring Fe, indicative of a covalent-like bonding. In contrast, the spin densities for the O$_i$ defect are all highly localized on the O, Fe, and Pt, more indicative of ionic bonding between the O and the Fe. }\label{fig:interstitial_IC}
\includegraphics{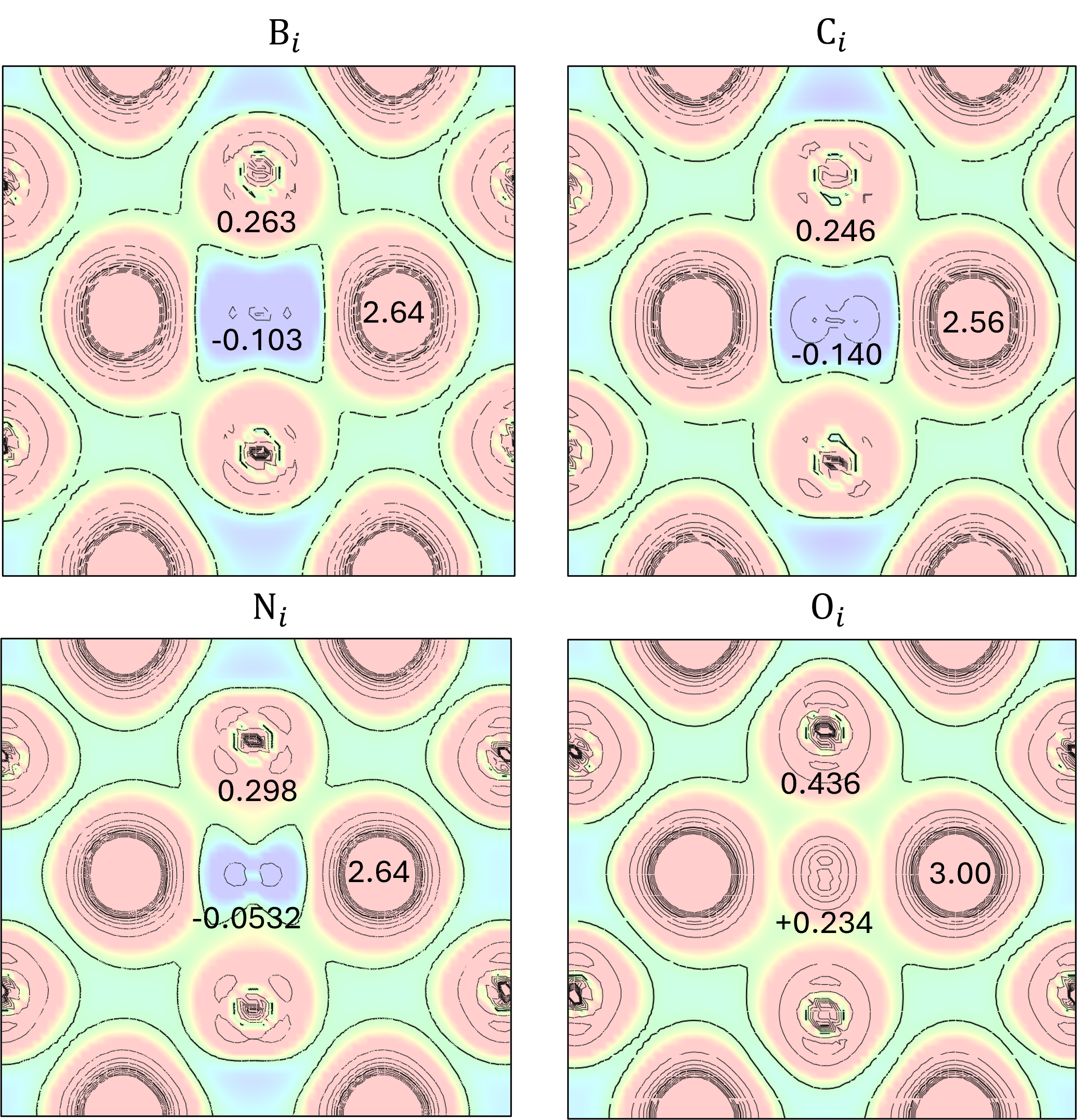}
\end{figure}

The redistribution of charge and spin on the nearest-shell Fe is consistent with the picture that the Fe-$X$ bonding changes character from what can be characterized as (mostly) covalent or metallic for Fe-B to mostly ionic for Fe-O. Figure~\ref{fig:interstitial_IC} shows contours in the spin densities for interstitial B, C, N, and O in an (100) plane cut through the defect. The figure shows that for B$_i$, N$_i$, and C$_i$, the defect density has 3d-like in-plane symmetry, most pronounced for N$_i$ with a doughnut-like shaped spin density on the N. The O$_i$ defect, in contrast, shows highly localized spin densities, consistent with more ionic bonding in this system.

The defect-induced spin moment change $\Delta M$ is smaller in magnitude for all defects in the 256+1-atom cell compared to the 108+1-atom cell (see Table~\ref{table:2}). This may at first seem somewhat surprising as ground state properties such as atomic structure, charge density, and the converged strain energy indicate that the both sizes of systems were well converged. Figures~\ref{fig:TableIII_figure_q} and~\ref{fig:TableIII_figure_m} show that the changes to the Hirshfeld charges and spin moments on Fe compared to pristine FePt decay rapidly away from the defect site (see Table~\ref{table:3} in Appendix~\ref{appendixB} for details). However, as we noted earlier, the perturbations to the Pt charge and spin moment extend farther out, to the fourth shell about the defect. This may be difficult to discern in the figures, as the differences are between 3rd and 4th shell values and bulk values are small, but is shown more clearly in Table~\ref{table:3}. We suspect that these longer-range perturbations are what cause the difference between the 108- and 256-atom cell results: these perturbations, even without SOC, extend far enough that they have not fully recovered their bulk values in the 108-atom cells. Furthermore, the introduction of point defects in FePt may cause other long-rang perturbations in the charge and spin densities, such as Friedel oscillations\cite{Friedel1958}, which appear to be absent in Table~\ref{table:3} and may be caused or amplified by SOC. The calculation of the Hirshfeld spin moments in FHI-aims do not include SOC but are based on the fully converged electronic eigenstates in the absence of SOC. In order to fully capture longer-range spin density perturbation, which by extension are then responsible for the relatively large difference in $\Delta_{\rm MAE}$ between the 108- and 256-atom cells, one may need fully self-consistent SOC calculations. To that end, we performed self-consistent calculations including SOC using the OpenMX code\cite{Ozaki2003_PAO,Ozaki2004_Basis,Ozaki2005_Projector}, as described in the Methods section, Sec.\ref{sec:methods}.  

\begin{figure}\caption{Difference in the $m_x$ spin density component of the spin density in a (100) plane though the B defect between the system with the defect (256+1 atoms) and a 256-atom reference system with the defect removed but Fe and Pt kept in the same positions. The B defect position is indicated by the large green dot near the center, with Fe (Pt) positions indicated by smaller red (green) dots. This figure was produced using a python script generated by Microsoft Copilot GPT-5.6 that in assembled the figure from the OpenMX xsf output files.}
\includegraphics[width=\textwidth]{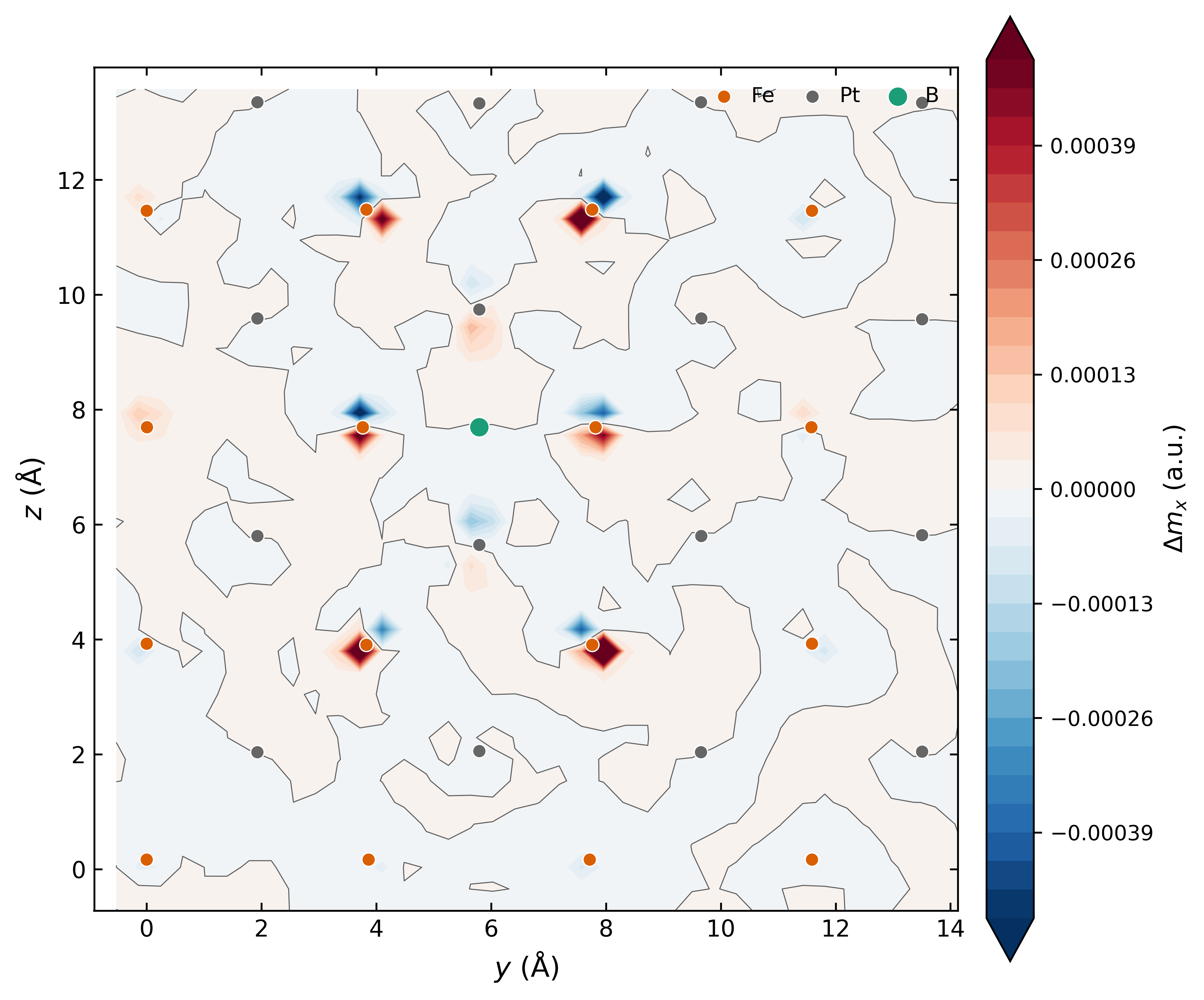}
\label{fig:B_mx_diff}
\end{figure}

Figures~\ref{fig:B_mx_diff} shows plots of the $m_x$ component of 
the difference in the $m_x$ spin density component between the system with the B interstitial and the same system with the B removed but Fe and Pt kept in the same positions as with B present. 
The spin density is depicted in a (100) plane through the B$_i$ defect, with the large green dot at the center indicating the position of the B atom, and red (green) dots indicating the positions of Fe (Pt) atoms. A similar depiction of the spin density of just the B$_i$ system would show the same qualitative result; subtracting the spin density from the system with the defect just makes the relevant features of the figure clearer. 
The spin density was interpolated from the cube output files onto the selected plane, which introduces slight errors. (The cube coordinates do not pass exactly through the B$_i$. The maximum distance from a grid point in the OpenMX xsf spin density files to an atomic site was less than 0.35~{\AA}, with the (001) grid plane closest to the defect a distance of 0.141~{\AA} from the grid plane.) We confirmed that plotting the spin densities slightly off the grid planes does not qualitatively change our conclusions. Figure~\ref{fig:B_mx_diff} clearly shows something that can not be ascertained from the non-SOC calculations: the spin densities around the second-nearest Fe neighbors to B (in the planes above and below the B$_i$ defect) are clearly distorted and have acquired an approximately $\pm45^\circ$ tilt relative to the bulk-like spin density distributions along the crystallographic $c$ axis.  
We note that the magnitude of the $m_x$ components on the second-shell Fe are rather small,  but clearly visible. Beyond the second shell, a spin density difference is barely discernible. (see Table~\ref{table:openmx_BO_spin_orbital} in Appendix~\ref{appendixB} for details). While we cannot with certainty infer any long-range Friedel oscillations\cite{Friedel1958} in the spin density, these figures show that the perturbations in the spin density extend beyond the first-neighbor shell of the B, and it is reasonable to assume that the perturbations of the spin density beyond the first-neighbor shell will also affect the MAE of the system.

\begin{figure}\caption{Difference in the $m_x$ spin density component of the spin density in a (100) plane though the O defect between the system with the defect (256+1 atoms) and a 256-atom reference system with the defect removed but Fe and Pt kept in the same positions. The O defect position is indicated by the large green dot near the center, with Fe (Pt) positions indicated by smaller red (green) dots. This figure was produced using a python script generated by Microsoft Copilot GPT-5.6 that in assembled the figure from the OpenMX xsf output files.}
\includegraphics[width=\textwidth]{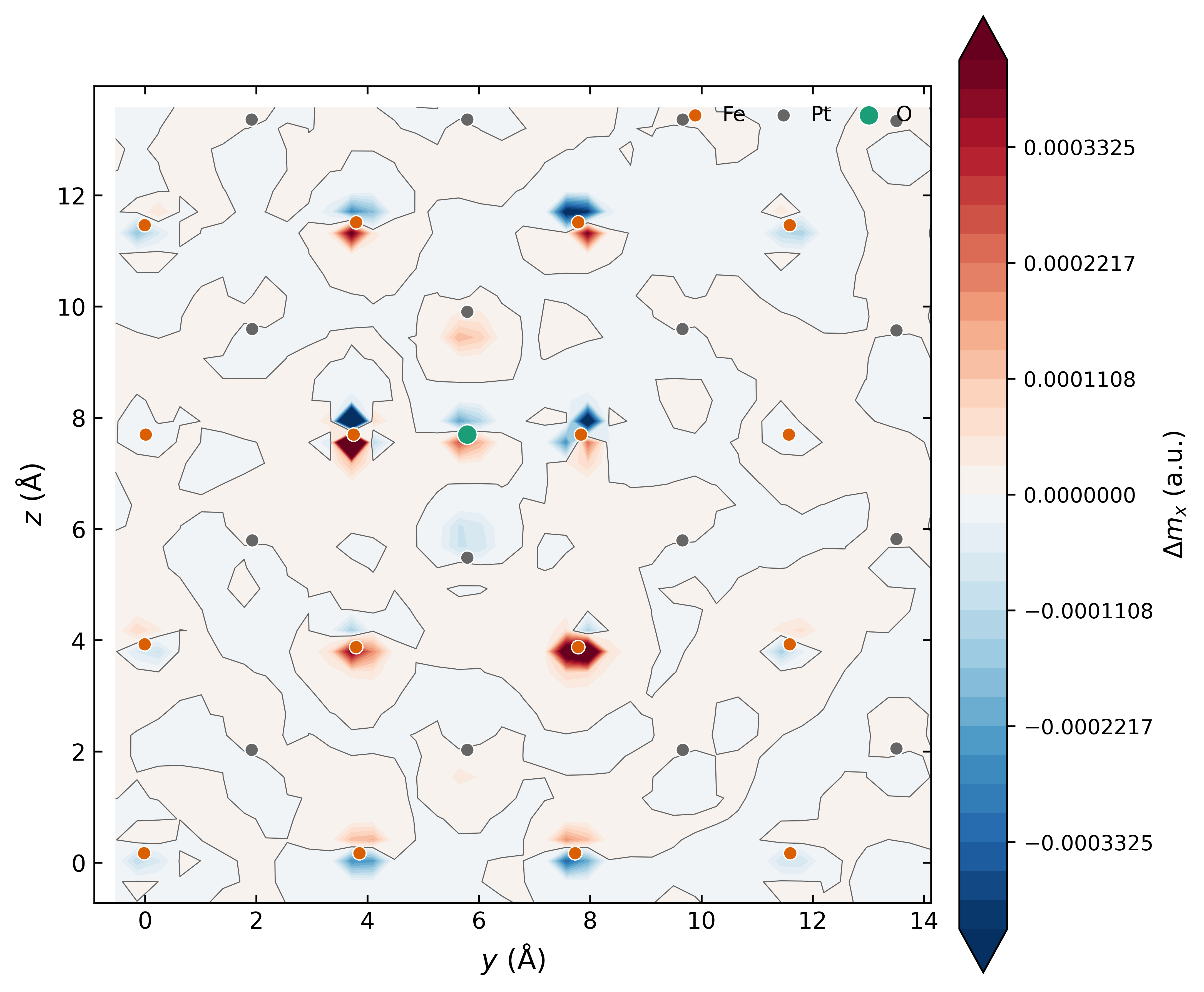}
\label{fig:O_mx_diff}
\end{figure}

\begin{figure}
    \caption{Mulliken spin moment components $m_z$ on Fe and Pt sites in a B$_i$ system (left panel) and O$_i$ system (right panel) as function of the distance $r$ from the defect. This figure was produced by Microsoft Copilot GPT-5.6 using a python script that in assembled the figure from the OpenMX xsf output files. }
    \includegraphics[width=\textwidth]{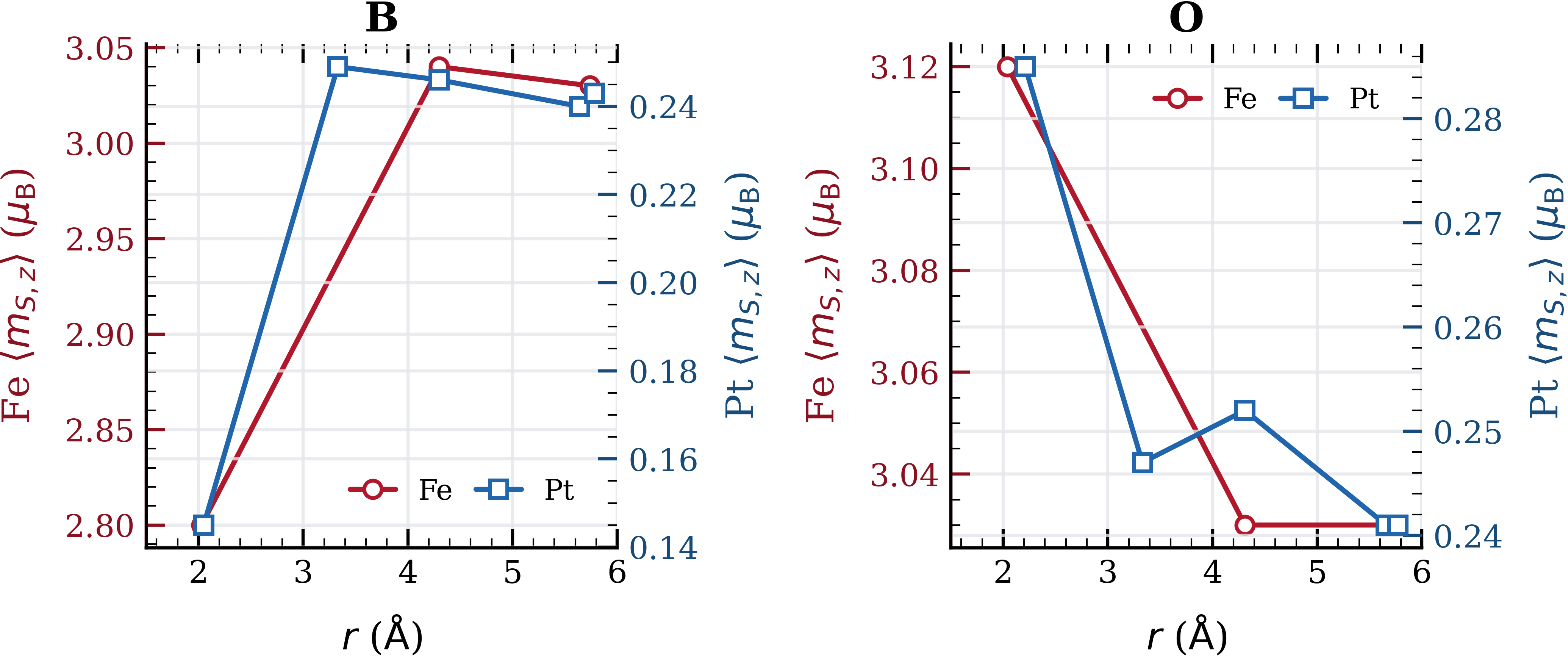}
\label{fig:TableIV_fig}
\end{figure}

In Fig.~\ref{fig:O_mx_diff} we similarly show the difference in the $m_x$ spin density component between a 256-atom system with the O interstitial defect and a 256-atom system without, but with the Fe and Pt kept in the same positions as with the defect present. There are some similarities to the B system: the second-shell Fe have an $m_x$ difference in spin density that is rotated relative to the $c$ axis, and the $m_x$ density difference is barely discernible beyond the second-shell neighbors to the defect. There are some differences between the B and O systems: the $m_x$ difference densities are rotated in opposite direction in the two systems, and we see a much clearer accumulation of $m_x$ spin density on the O site, consistent with its relatively large spin moment, and the $m_x$ components are about two times larger than for the B system.
 Figure~\ref{fig:TableIV_fig} shows the $m_z$ components of the Mulliken moments on Fe and Pt in 256-atom B$_i$ and O$_i$ systems as function of distance $r$ from the defect.

Figure~\ref{fig:TableIV_fig} and Table~\ref{table:openmx_BO_spin_orbital} in Appendix~\ref{appendixB} show the same qualitative and quantitative differences between the B$_i$ and O$_i$ defect systems as the corresponding data from FHI-aims (see Fig.~\ref{fig:TableIII_figure_m} and Table~\ref{table:3} in Appendix~\ref{appendixB}): B$_i$ carries an antiparallel moment and substantially suppresses both Fe and Pt moments in the first shell, whereas O$_i$ carries a parallel moment and enhances the moments of both Fe and Pt first shells. Yet both perturbations become much smaller after only a few coordination shells. The transverse (perpendicular to $z$) response behaves differently from the longitudinal (parallel to $z$) response: the closest Fe atoms remain almost collinear, while the largest SOC-induced canting occurs in more distant shells, with O producing a much stronger transverse response in the second-shell Fe than does B. For both the B$_i$ and O$_i$ defect systems, the Pt spin (and orbital) moments recover their bulk-like value more slowly than the Fe moments.

\clearpage
\section{Summary and Conclusions}\label{sec:summary}
We have presented carefully converged first-principles calculations of the structural and magnetic properties of defective L1$_0$ FePt with substitutional Co, Cu, Ag, and Au, and interstitial B, C, N, and O defects in the dilute limit. The substitutional defects, with Co on Fe sites, and Cu, Ag and Au on Pt sites, cause minimal structural distortions and changes to the magnetic properties, with a change in spin moment $M$ and MAE per f.u. less than 1.3\% and 3\%, respectively. The interstitial positions are preferably on octahedral sites in the Fe (001) plane, with the defect in the octahedral center formed by near-neighboring Fe and Pt, although the energy difference between these sites and analogous sites in the Pt (001) planes is very small. The structures and relaxed strains have converged already in a 108-atom base cell with minimal structural distortions beyond the nearest-neighbor shells of Fe and Pt. The loss in spin magnetic moment is largest for the B defect, and decreases going from B to C and N, and the total spin moment {\em increases} with the O defect. The change in moment and the examination of spin densities are consistent with the Fe-defect bonding changing from metallic or covalent character for B$_i$ to ionic character for O$_i$. The loss in MAE is substantial, up to 15\% for a $\sim1$\% defect concentration. Calculations using a 256-atom base cell show significant differences in the magnetic properties, in particular the MAE, between the 108- and 256-atom cells. This shows that although structure and non-perturbative (no SOC) ground state properties are converged for the 108-atom cell, non-SOC spin moments and SOC-induced changes, in particular on the Pt, have ranges long enough that they cannot converged towards their L1$_0$ FePt values in the 108-atom cell. 
The long range of the self-consistent SOC spin density is clearly shown in plots of the difference in the $m_x$ spin density component between the defective system and a reference system with the defect removed. There is a clear change near the second-shell Fe with a tilt in the $m_x$ spin density component relative to the $c$ axis, and a possibly a hint of a change in the $m_x$ spin density at the third-shell Fe sites. As the magnetic moment perturbations have relaxed more fully in the 256-atom cell, the total MAE reduction with a single interstitial defect is smaller in the 256-atom cell than in the 108-atom cell. Although we cannot with certainty state that the defect-induced changes in the MAE in the 256-atom cell are the dilute-limit values, we believe they are close. The total MAE reduction for the 256-atom cell for single defects is very large, ranging from about 6~meV for B$_i$ to 17~meV for N$_i$, compared to the MAE of about 3~meV per f.u. for L1$_0$ FePt. 

One important application for L1$_0$ FePt is as recording medium in HAMR magnetic recording. The grains in a HAMR recording medium have diameters of about 7~nm and form cylinder-like grains of heights around 10~nm\cite{hono2019l10}. The manufacturing process is high-throughput sputtering, and, for example, boron, carbides, nitrides or oxides can be added to FePt for segregation; elements such as Co or Cu can be added to tune the intrinsic properties such as $T_C$ or saturation magnetization density $M_S$, and elements such as Ag or Au can be added to enhance the kinetics of the ordering process. We here examined the effect of a handful of possible elements on the magnetic properties in the dilute limit of these elements. The metallic substitutional defects have no detrimental effects beyond their intended purposes. In particular, Ag and Au left behind after L1$_0$ ordering do not cause any concerning degradation of the magnetic properties.
The picture is different for B, C, N, and O, that may be introduced in segregants. 
Because the manufacturing process is rather fast, segregants may not have time to fully diffuse to grain boundaries, but some small number may be left behind. Our work affirms that even a small number of segregants left behind in the FePt grain may have very large impacts on the magnetic anisotropy energy. This may lead to grains that have distributions of anisotropy energy densities, which in turn may degrade the quality of the recording process on the recording medium. Future work may be able to combine large-scale first-principles DFT calculations with molecular dynamics simulations to directly calculate the distributions of interstitial defects and anisotropy energy densities at elevated temperatures and their effects on magnetic recording. 

\begin{acknowledgments}
The authors thank Ganping Ju and Pin-Wei Huang for insightful comments. V. B. and X. H. acknowledge funding support from Seagate Technology, LLC. Part of this work was performed at the Center for Nanoscale Materials, a U.S. Department of Energy Office of Science User Facility, and was supported by the U.S. DOE, Office of Basic Energy Sciences, under Contract No. DE-AC02-06CH11357.  

The atomic structure shown in Fig. \ref{fig:bond_distortions} and the spin densities in Fig.\ref{fig:interstitial_IC} were plotted using VESTA software\cite{Momma2011VESTA}. 

This work was assisted by Microsoft Copilot GPT-5.6, used for generating python scripts from xsf-format files, which were then used to generate figures~\ref{fig:B_mx_diff} and~\ref{fig:O_mx_diff}, and also used to assemble Figs.~\ref{fig:TableIII_figure_q},~\ref{fig:TableIII_figure_m}, and~\ref{fig:TableIV_fig} from the Hirshfeld and Mulliken charges output by FHI-aims and OpenMX, respectively. All AI-generated content was reviewed, edited, and verified by the authors. The authors confirm that AI was not used to replace human judgment or authorship, and that all figures were verified for accuracy and copyright compliance.
\end{acknowledgments}

\appendix\section{FHI-aims convergence}\label{appendixA}
With the FHI-aims code we first checked k-point mesh convergence, basis set convergence, and effect of Fermi surface smearing for a 2-atom FePt primitive unit cell with $a=3.86$~{\AA} and $c=3.76$~{\AA}. Using a default\_2020 tight basis set with added two Tier-2 orbitals, a very large basis set, to avoid basis-set dependence in the k-point convergence study. We first converged the 2-atom unit cell using this basis set and $16\times16\times12$ k-point mesh, and a Fermi surface smearing of 0.01~eV (we confirmed that at this and smaller, the Fermi surface smearing does not change any results). We used the FHI-aims self-consistent field (SCF) criteria sc\_accuracy\_rho=$1.0d-7$, sc\_accuracy\_eev=$1.0d-6$, and sc\_accuracy\_etot=$1.0d-7$ for a full unit cell bfgs relaxation with a force criterion of maximum atomic forces~$<0.005$~eV/{\AA}. With the converged 2-atom primitive unit cell, the same basis set and SCF convergence criteria, we calculated the total spin magnetic moment per f.u. and MAE per f.u. as function of k-point mesh. We found that the MAE and total spin magnetic moment are well converged with a $24\times24\times18$ k-point mesh. This was assessed as the differences obtained by further densifying the k-point mesh were less than 0.1~meV for the total MAE, and about $0.005$~$\mu_B$ for the total magnetic spin moment. Based on this convergence test, we used a $12\times12\times12$ k-point mesh for the 4-atom pseudo-fcc unit cell. We then scaled this k-point mesh to the larger unit cells to maintain the same k-point density in reciprocal space.

For computations using the larger 108- and 256-atom unit cell, we used the default\_2020 tight basis set without the extra Tier-2 orbitals as the difference in MAE between these two basis set was less than 0.03~meV per f.u. The geometric relaxations for the large cells were done with fixed lattice vectors, obtained simply by scaling the pristine FePt lattice vectors, and with the internal coordinates relaxing until maximum atomic forces were less than 0.01~eV/{\AA}. All these calculations were done using the FHI-aims default SCF convergence criteria. 

\section{Charges and spin moments}\label{appendixB}
Table~\ref{table:3} shows an analysis of Hirshfeld charges and spin moments of the defect and on Fe and Pt in the atomic shells about the interstitial defect calculated from converged charge and spin densities {\em without} SOC.
\begin{table}
\caption{\label{table:3}Shell-averaged Hirshfeld charges $q$ and spin moments $m$ away from B, C, N, and O interstitials in L1$_0$ FePt. Distances $r$ are shell-averaged minimum-image distances from the interstitial. Fe1 contains the four nearest in-plane Fe atoms and Pt1 the two nearest axial Pt atoms. The final ``far'' row for each species is the average over atoms more than 6~\AA{} from the interstitial and is used here as the bulk-like reference within the finite defective supercell. It should therefore not be interpreted as an independently calculated pristine-FePt value.}
\begin{ruledtabular}
\begin{tabular}{ccccccc}
Defect & Site/shell & $N$ & $r$ (\AA) & $q$ ($e$) & $m$ ($\mu_{\rm B}$) & $\Delta m$ ($\mu_{\rm B}$) \\
B & B & 1 & 0 & $-0.230$ & $-0.103$ & -- \\
 & Fe1 & 4 & 2.03 & $-0.097$ & 2.64 & $-0.271$ \\
 & Fe2 & 16 & 4.30 & $-0.112$ & 2.91 & $-0.007$ \\
 & Fe3 & 20 & 5.74 & $-0.111$ & 2.91 & $-0.006$ \\
 & Fe far & -- & $>6$ & $-0.110$ & 2.91 & 0 \\
 & Pt1 & 2 & 2.05 & $+0.170$ & 0.263 & $-0.131$ \\
 & Pt2 & 8 & 3.33 & $+0.119$ & 0.392 & $-0.002$ \\
 & Pt3 & 8 & 4.30 & $+0.112$ & 0.395 & $+0.001$ \\
 & Pt4 & 2 & 5.64 & $+0.109$ & 0.388 & $-0.006$ \\
 & Pt5 & 8 & 5.78 & $+0.111$ & 0.393 & $-0.001$ \\
 & Pt far & -- & $>6$ & $+0.111$ & 0.394 & 0 \\
\hline
C & C & 1 & 0 & $-0.228$ & $-0.140$ & -- \\
 & Fe1 & 4 & 1.96 & $-0.089$ & 2.56 & $-0.360$ \\
 & Fe2 & 16 & 4.29 & $-0.113$ & 2.91 & $-0.007$ \\
 & Fe3 & 20 & 5.74 & $-0.111$ & 2.91 & $-0.006$ \\
 & Fe far & -- & $>6$ & $-0.110$ & 2.92 & 0 \\
 & Pt1 & 2 & 2.06 & $+0.183$ & 0.246 & $-0.149$ \\
 & Pt2 & 8 & 3.34 & $+0.114$ & 0.397 & $+0.003$ \\
 & Pt3 & 8 & 4.29 & $+0.111$ & 0.391 & $-0.004$ \\
 & Pt4 & 2 & 5.64 & $+0.110$ & 0.390 & $-0.004$ \\
 & Pt5 & 8 & 5.77 & $+0.111$ & 0.392 & $-0.002$ \\
 & Pt far & -- & $>6$ & $+0.111$ & 0.395 & 0 \\
\hline
N & N & 1 & 0 & $-0.199$ & $-0.053$ & -- \\
 & Fe1 & 4 & 1.96 & $-0.081$ & 2.64 & $-0.272$ \\
 & Fe2 & 16 & 4.30 & $-0.113$ & 2.91 & $-0.004$ \\
 & Fe3 & 20 & 5.74 & $-0.111$ & 2.91 & $-0.009$ \\
 & Fe far & -- & $>6$ & $-0.110$ & 2.92 & 0 \\
 & Pt1 & 2 & 2.11 & $+0.170$ & 0.298 & $-0.096$ \\
 & Pt2 & 8 & 3.33 & $+0.109$ & 0.400 & $+0.006$ \\
 & Pt3 & 8 & 4.29 & $+0.111$ & 0.393 & $-0.002$ \\
 & Pt4 & 2 & 5.65 & $+0.111$ & 0.389 & $-0.005$ \\
 & Pt5 & 8 & 5.77 & $+0.111$ & 0.390 & $-0.004$ \\
 & Pt far & -- & $>6$ & $+0.111$ & 0.395 & 0 \\
\hline
O & O & 1 & 0 & $-0.185$ & $+0.234$ & -- \\
 & Fe1 & 4 & 2.04 & $-0.065$ & 3.00 & $+0.089$ \\
 & Fe2 & 16 & 4.31 & $-0.113$ & 2.91 & $-0.007$ \\
 & Fe3 & 20 & 5.75 & $-0.111$ & 2.90 & $-0.011$ \\
 & Fe far & -- & $>6$ & $-0.110$ & 2.91 & 0 \\
 & Pt1 & 2 & 2.21 & $+0.143$ & 0.436 & $+0.041$ \\
 & Pt2 & 8 & 3.33 & $+0.105$ & 0.391 & $-0.004$ \\
 & Pt3 & 8 & 4.31 & $+0.112$ & 0.402 & $+0.007$ \\
 & Pt4 & 2 & 5.66 & $+0.111$ & 0.392 & $-0.003$ \\
 & Pt5 & 8 & 5.77 & $+0.111$ & 0.390 & $-0.005$ \\
 & Pt far & -- & $>6$ & $+0.111$ & 0.395 & 0 \\
\end{tabular}%
\end{ruledtabular}
\end{table}

Table~\ref{table:openmx_BO_spin_orbital} shows a shell-based analysis of the atomic moments from the self-consistent SOC calculations using OpenMX. We note that in particular the B$_i$ spin moments differ in magnitude from the spin moments obtained from FHI-aims; however, OpenMX uses a Mulliken analysis, while for FHI-aims we used Hirshfeld spin moments. For comparison, the OpenMX total magnetic spin moment for the B$_i$ (O$_i$) system is 418.635~$\mu_B$ (420.337~$\mu_B$), about 3~$\mu_B$ smaller than from the FHI-aims calculations in which SOC was {\em not} included in the total spin moments. 
\begin{table}[h!]
\caption{ Shell-resolved OpenMX spin and orbital magnetic moments around interstitial B and O defects in L1$_0$ FePt. The magnetization is predominantly along the $z$ axis. Here, $N$ is the shell multiplicity, $r$ is the mean distance from the interstitial, $\langle m_{S,z}\rangle$ and $\langle m_{L,z}\rangle$ are the shell-averaged $z$ components of the spin and orbital moments, respectively, while $|m_{S,x}|_{\rm max}$ is the largest absolute value of $m_{S,x}$ within a shell; the corresponding value of $|m_{L,x}|_{\rm max}$ is less than 0.01. All magnetic moments are in $\mu_{\rm B}$, rounded off to two decimal points. } \label{table:openmx_BO_spin_orbital} \begin{ruledtabular} 
\begin{tabular}{llrrrrrr} Defect & Shell & $N$ & $r$ (\AA) & $\langle m_{S,z}\rangle$ & $|m_{S,x}|_{\rm max}$ & $\langle m_{L,z}\rangle$\\
\hline B & defect & 1 & 0 & $-0.40$ & 0.00 
& 0.00\\
B & Fe1 & 4 & 2.03 & 2.80 & 0.00 & 0.07\\
B & Fe2 & 16 & 4.30 & 3.04 & 0.02 & 0.07\\
B & Fe3 & 20 & 5.74 & 3.03 & 0.01 & 0.07\\
B & Fe far & - & $>6.93$ & 3.04 & 0.01 & 0.07\\
[2pt] B & Pt1 & 2 & 2.05 & 0.15 & 0.00 & 0.06\\
B & Pt2 & 8 & 3.33 & 0.25 & 0.00 & 0.07\\
B & Pt3 & 8 & 4.30 & 0.25 & 0.00 & 0.07\\
B & Pt4 & 2 & 5.64 & 0.24 & 0.00 & 0.07\\
B & Pt5 & 8 & 5.78 & 0.24 & 0.00 & 0.07\\
B & Pt far & - & $>6$ & 0.25 & 0.00 & 0.07\\
[4pt] O & defect & 1 & 0 & 0.22 & 0.00 & 0.00\\
O & Fe1 & 4 & 2.04 & 3.12 & 0.00 & 0.07\\
O & Fe2 & 16 & 4.31 & 3.03 & 0.05 & 0.07\\
O & Fe3 & 20 & 5.75 & 3.03 & 0.01 & 0.07\\
O & Fe far & - & $>6$ & 3.04 & 0.03 & 0.07\\
[2pt] O & Pt1 & 2 & 2.21 & 0.29 & 0.00 & 0.08\\
O & Pt2 & 8 & 3.33 & 0.25 & 0.00 & 0.07\\
O & Pt3 & 8 & 4.31 & 0.25 & 0.00 & 0.07\\
O & Pt4 & 2 & 5.66 & 0.24 & 0.00 & 0.07\\
O & Pt5 & 8 & 5.77 & 0.24 & 0.00 & 0.07\\
O & Pt far & - & $>6$ & 0.25 & 0.00 & 0.07\\
\end{tabular} \end{ruledtabular}
\end{table}

\clearpage
\subsubsection{References}
\bibliography{FePt_defects}
\end{document}